%% file: main_arxiv.tex
\documentclass[journal]{IEEEtran}
\usepackage{amsmath,amssymb,amsthm}
\usepackage{booktabs}
\usepackage{tikz}
\usepackage{pgfplots}
\pgfplotsset{compat=1.16}
\usetikzlibrary{positioning,arrows.meta,fit,backgrounds,calc}
\usepackage{cite}
\usepackage[hidelinks]{hyperref}

\newcommand{\coi}[1]{\mathrm{CoI}^{#1}}
\newtheorem{proposition}{Proposition}
\theoremstyle{remark}

\begin{document}
\title{Model-Based Iterative Decoding of Incremental\\ $\Delta\Sigma$ Converters Using a Modulator Replica}
\author{Ealwan~Lee%
\thanks{This work has been submitted to the IEEE for possible publication. Copyright may be transferred without notice, after which this version may no longer be accessible.}%
\thanks{E. Lee is with SKAIChips Co., Ltd. (e-mail: ewlee@skaichips.co.kr).}}
\markboth{}{}
\maketitle

\begin{abstract}
An incremental delta-sigma converter is usually decoded by a cascade of
integrators, a linear filter that leaves part of the bitstream information
unused. This letter keeps the decimator and reuses it: after the conversion, the same
decimator filters the output of a digital replica of the modulator driven by
the current estimate, and the difference to the observed output corrects the
estimate.
With a prefilter, the decimator output equals the input times $M^N$ plus a
filtered quantization error of the modulator, so the decoder needs no
constant other than this power of two, and the error after the first pass is
expressed by that quantization error. Without thermal noise, eight passes improve the SNR over the best linear
filter by 5.3 and 7.1\,dB at decimation ratios 64 and 128. The replica must match the structure, the first
integrator gain and the reset of the modulator; its parameters are fitted to
decimator outputs at known inputs, once for all decimation ratios.
\end{abstract}

\begin{IEEEkeywords}
Incremental ADC, delta-sigma modulation, nonlinear decoding, cascade of
integrators, iterative decoding.
\end{IEEEkeywords}

\section{Introduction}
\IEEEPARstart{A}{n} incremental $\Delta\Sigma$ converter samples and holds
its input $u$, resets the modulator and the digital filter, runs the
modulator for $M$ clock cycles, and produces one output per conversion
\cite{markus04}. The modulator's feedback forces the average of its output
$v$ to follow $u$; since its states start from zero in every conversion,
a given input always produces the same bitstream. The decimator, usually a
cascade of $N$ integrators ($\coi N$) read once per conversion \cite{tan20},
turns it into the estimate. Linear decimators have been optimized for noise
\cite{steensgaard08,wang23}, but a linear filter maps many different
bitstreams to the same output, so part of the information that the
bitstream carries about a constant input is not used \cite{hein92}.

Bit-level decoders recover part of it: they track upper and lower bounds
on $u$ bit by bit \cite{hein92,kavusi06}, use consistent estimates
\cite{thao94} or recursive structure \cite{mcilrath02}, or keep the bound
found last for thermal averaging \cite{wang20}. They replace the decimator by a separate datapath. In practice the cascade
of integrators is retained: it needs only adders, the decimation ratio is
changed by the number of cycles, it averages thermal noise, and errors of the modulator coefficients appear at
its output mainly as gain and offset errors (Table~\ref{tab:mis}, column
``linear''), which the gain and offset calibration of the converter removes. With the
prefilter of \cite{lee26} its gain is $M^N$. Closest to this letter
is the iterative decoding of free-running $\Delta\Sigma$ converters
\cite{kafashan12,marvasti09}: the estimate is passed again through a model
of the modulator and a low-pass filter, and the difference to the observed
output corrects it.

This letter applies that iteration after the existing decimator of an
incremental converter (Fig.~\ref{fig:sys}). The decimator is not modified,
and the converter is unchanged when the decoder is not used. After the
conversion the same decimator filters the output of a replica of the
modulator, and the value stored between passes is the decimator output, not
the bitstream. Since the decoder
needs only the decimator output and a model of the modulator, it can also run outside
the converter on the output words, and the model can be supplied
or updated later. Unlike a free-running converter, an incremental converter
starts every conversion from the same reset state, so the replica
reproduces the quantization error of the modulator. The iteration is that of
\cite{kafashan12}; what is new is that, with the reset and the prefilter, it
needs no constant that depends on $M$. The contributions are: (i) the
decomposition of the decimator output into the input times $M^N$ and a
filtered quantization error of the modulator
(Proposition~\ref{prop:dec}), so that the decoder contains no constant
that depends on $M$; (ii) an expression for the error after each pass and
the optimal first step size (Proposition~\ref{prop:step}); (iii) the effect
of a mismatch between modulator and replica; and (iv) the fitting of the replica parameters to decimator outputs at known
inputs, once for all decimation ratios. The decimator gain, the decoder and the replica
parameters do not depend on $M$; the improvement, the tolerance on the
replica and the word lengths do, and their dependence on $M$ is given.

\input{fig_sys}

\section{Output of the Cascade Decimator}
\input{fig_mod}
In conversion $i$ the modulator of Fig.~\ref{fig:mod} is reset and
delivers $v[M{\cdot}i+j]$, $j=1,\dots,M$; for one conversion we write $v[j]$.
After the reset, for $j=1,\dots,M$,
\begin{align*}
x_1[j]&=x_1[j-1]+a_1(u-v[j-1]),\\
x_2[j]&=x_2[j-1]+a_2(x_1[j]-v[j-1]),\\
v[j]&=Q(x_2[j]),
\end{align*}
with $x_1[0]=x_2[0]=v[0]=0$, $a_1=a_2=1$ and a three-level quantizer with
thresholds $\pm\tfrac12$. With the quantization error $q[j]=v[j]-x_2[j]$,
eliminating $x_1$ gives
\begin{equation}
v[j]=u+q[j]-2q[j-1]+q[j-2],\qquad q[0]=q[-1]=0.
\label{eq:loop}
\end{equation}

The $\coi N$ is preceded by the prefilter $A(z)$, the Euler--Frobenius
polynomial of degree $N-1$ \cite{lee26}, whose coefficients are the
Eulerian numbers: $A(z)=1+z^{-1}$ for $N=2$ and $1+4z^{-1}+z^{-2}$ for
$N=3$, cleared at the reset. By Worpitzky's identity \cite{gkp} the DC gain
of the decimator is then $M^N$ for every $M$, and the weight of $v[j]$ is
$W_j=(M+1-j)^N-(M-j)^N$.

\begin{proposition}\label{prop:dec}
With the prefilter $A(z)$, the output $y_N$ of the $\coi N$ is, for $N=2$
and $N=3$,
\begin{align*}
y_2&=u\,M^2+q[M-1]+q[M],\\
y_3&=u\,M^3+6\textstyle\sum_{j=1}^{M-2}q[j]+5\,q[M-1]+q[M].
\end{align*}
\end{proposition}
\begin{proof}
Insert \eqref{eq:loop} in $y_N=\sum_{j=1}^MW_jv[j]$. The $u$ terms give
$u\sum_jW_j=u\,M^N$. The coefficient of $q[j]$ is
$W_j-2W_{j+1}+W_{j+2}$ with $W_{M+1}=W_{M+2}=0$, which is $0$, $1$, $1$
for $N=2$ and $6$, $5$, $1$ for $N=3$ ($j\le M-2$, $j=M-1$, $j=M$). These
second differences are constant for $j\le M-2$ because, with the prefilter,
$W_j$ is the first difference of $(M+1-j)^N$ \cite{lee26}.
\end{proof}

The decimator gain is $M^N$, which is a shift when $M$ is a power of two;
without the prefilter it is $\binom{M+N-1}{N}$, and the decoder would need a
constant for every $M$. The remaining terms are quantization errors of the
modulator. For $\coi2$, whose order equals that of the modulator, the output
contains only the last two errors, $|y_2/M^2-u|\le2\max|q|/M^2$, so there is
no accumulated error for a replica to remove. For $\coi3$ the errors of the
whole conversion are summed. Their mean is not zero and depends on $u$: the
loop sets the means of $v$ and $x_1$ to $u$, but the mean of $x_2$, and
therefore of $q$, is determined by the quantizer. The replica of Section~III
reproduces this error. Proposition~\ref{prop:dec} is derived for the loop of
Fig.~\ref{fig:mod}; for another loop, \eqref{eq:loop} and the terms of
the first cycles after the reset have to be derived for that loop. In the following, $y[i]$ is the output of the
$\coi N$ for conversion $i$, and $N=3$ is used with the second-order
modulator.

\section{Replica Decoder}
Let $\mathcal R$ be a digital replica of the modulator: for a held input
$\hat u$ it runs the recursion of Section~II from the reset state and
returns $M$ outputs; let $Y(\hat u)$ be the $\coi N$ output for them. By
Proposition~\ref{prop:dec}, $Y(u)=M^Nu+\epsilon(u)$, with
$\epsilon(u)=6\sum_{j\le M-2}q[j]+5q[M-1]+q[M]$ for $N=3$, and for an exact
noise-free replica $y[i]=Y(u)$. With $k=0,\dots,K-1$ counting the passes,
the decoder is
\begin{equation}
\begin{aligned}
\hat u_0[i]&=\frac{y[i]}{M^N},\\
\hat u_{k+1}[i]&=\hat u_k[i]+\mu\,\frac{y[i]-\hat y_k[i]}{M^N},
\quad \hat y_k[i]=Y(\hat u_k[i]),
\end{aligned}
\label{eq:iter}
\end{equation}
and its output is $\hat u_K[i]$. One pass is one iteration of
\eqref{eq:iter}: in pass $k$ the replica produces $\hat v_k[M{\cdot}i+j]$, and the
decimator converts them into $\hat y_k[i]$. The correction is divided by the
decimator gain; when $M$ and $\mu$ are powers of two, all operations are
shifts and additions. The estimate is in units of the input and requires no
gain or offset correction. With $\mu=1$, \eqref{eq:iter} is the iteration
of \cite{kafashan12} with the decimator and the replica as the distortion
operator.

\begin{proposition}\label{prop:step}
With an exact replica, $e_k=\hat u_k[i]-u$ satisfies $e_0=\epsilon(u)/M^N$
and
$e_{k+1}=(1-\mu)\,e_k+\mu\bigl(\epsilon(u)-\epsilon(\hat u_k)\bigr)/M^N$,
so that for the first pass
\[
\frac{\mathrm E[e_1^2]}{\mathrm E[e_0^2]}
=1-2\mu\frac{\mathrm E[\epsilon(u)\epsilon(\hat u_0)]}{\mathrm E[\epsilon(u)^2]}
+\mu^2\frac{\mathrm E[\epsilon(\hat u_0)^2]}{\mathrm E[\epsilon(u)^2]},
\]
minimized by
$\mu^\star=\mathrm E[\epsilon(u)\epsilon(\hat u_0)]/\mathrm E[\epsilon(\hat u_0)^2]$.
\end{proposition}
\begin{proof}
$y[i]=M^Nu+\epsilon(u)$ gives $e_0$; inserting
$\hat y_k[i]=M^N\hat u_k[i]+\epsilon(\hat u_k)$ in \eqref{eq:iter} gives
$e_{k+1}$; for $k=0$,
$e_1=\bigl(\epsilon(u)-\mu\,\epsilon(\hat u_0)\bigr)/M^N$, whose mean
square is quadratic in $\mu$.
\end{proof}

With $\mu=1$, $e_{k+1}=\bigl(\epsilon(u)-\epsilon(\hat u_k)\bigr)/M^N$:
the iteration ends where the replica reproduces the quantization error,
$\epsilon(\hat u_k)=\epsilon(u)$. The first pass removes the part of
$\epsilon(u)$ that is correlated with $\epsilon(\hat u_0)$. For the inputs of Section~IV the correlation
coefficient of $\epsilon(u)$ and $\epsilon(\hat u_0)$ is $0.890$ ($M=64$) and
$0.945$ ($M=128$), and $\mu^\star=0.93$ and $0.96$. Therefore $\mu=1$ is
used, for which the ratio is $-6.8$ and $-9.6$\,dB. With $\mu=1/2$, which is
also a shift, the SNR after $K=8$ passes is $0.4$ to $0.5$\,dB lower
(Fig.~\ref{fig:conv}).

The added logic is the replica (four adders, two comparators) and the
update (two adders); the decimator and the update need no multiplier. The word stored between passes
is $y[i]$ with $N\log_2M+2$ bits ($23$ at $M=128$), whereas the bitstream
has $2M$ bits. The replica states and the estimate have three integer bits
($|x_1|<2$ and $|x_2|<3.5$ for $|u|\le0.8$) and as many fractional bits as
the rms error of the decoder requires, $17$ at $M=128$; the added registers
then have $83$ bits at $M=128$. One pass takes $M$ cycles of the decimator,
so during the passes the replica and the decimator are clocked faster than
the modulator, or idle time is needed between conversions. For example, with a $1$\,MHz modulator
clock, $M=128$ and a $100$\,MHz clock during the passes, $K=8$ passes take
$10\,\mu$s, and the conversion takes $128\,\mu$s.

\section{Simulation Results}
The modulator of Section~II is simulated with white input-referred thermal
noise of standard deviation $\sigma$ (full scale $\pm1$); the replica has
no noise. The inputs are
DC values with $|u|\le0.8$, for which the states stay within $|x_2|<3.5$
for every $M$ simulated; the SNR is
$20\log_{10}\bigl(0.8/\sqrt2\big/e_{\mathrm{rms}}\bigr)$, referred to a
sinusoid of this amplitude, with $e_{\mathrm{rms}}$ the rms error over three
sets of $1000$ random inputs. The output of the replica decoder is used
without gain or offset correction. The linear filter, to which the decoder
is compared, is the better of $y_2/M^2$ and $y_3/M^3$, the latter after a
gain and offset fit.

\begin{table}[t]
\centering
\caption{SNR (dB). Paired differences to the linear filter vary by at most
$\pm0.6$\,dB between input sets}
\label{tab:main}
\setlength{\tabcolsep}{4pt}
\begin{tabular}{@{}rrccccc@{}}
\toprule
& & & \multicolumn{4}{c}{replica decoder, passes}\\
\cmidrule(lr){4-7}
$M$ & $\sigma$ & linear & 1 & 2 & 4 & 8\\
\midrule
64 & 0 & 76.7 & 78.7 & 80.9 & 81.6 & 82.0\\
64 & $10^{-4}$ & 76.4 & 78.2 & 80.0 & 80.4 & 80.7\\
64 & $5\!\cdot\!10^{-4}$ & 73.7 & 74.5 & 75.3 & 75.4 & 75.6\\
64 & $10^{-3}$ & 69.8 & 70.1 & 70.3 & 70.4 & 70.4\\
128 & 0 & 90.4 & 93.8 & 96.4 & 97.1 & 97.5\\
128 & $10^{-4}$ & 88.7 & 90.8 & 91.6 & 92.0 & 92.0\\
128 & $5\!\cdot\!10^{-4}$ & 79.4 & 79.6 & 79.6 & 79.6 & 79.6\\
128 & $10^{-3}$ & 74.5 & 73.7 & 73.7 & 73.7 & 73.7\\
\bottomrule
\end{tabular}
\end{table}

\input{fig_conv}

\subsection{SNR Improvement over the Linear Filter}
At $\sigma=0$ the SNR improvement over the linear filter is $2.0$, $4.2$
and $5.3$\,dB after one, two and eight passes at $M=64$, and $3.4$, $6.0$
and $7.1$\,dB at $M=128$ (Table~\ref{tab:main}). After eight passes the SNR
is within $0.4$\,dB of its value after $32$ passes, the largest number
simulated, for every $M$ of Table~\ref{tab:n}. The start value
$\hat u_0[i]$ is $4.8$ and $6.2$\,dB below the linear filter, because it
contains the input-dependent mean quantization error of Section~II, which
the gain fit of the linear filter partly removes; the first pass removes it
without a fit. The noise levels of Table~\ref{tab:main} range from about the
rms error of the linear estimate at $M=64$ ($8.3\cdot10^{-5}$) to $60$ times
that at $M=128$ ($1.7\cdot10^{-5}$). For $\sigma$ six times this error the
improvement is $1.9$\,dB ($M=64$, $\sigma=5\cdot10^{-4}$) and $3.3$\,dB
($M=128$, $\sigma=10^{-4}$); for twelve times ($M=64$, $\sigma=10^{-3}$) it
is $0.6$\,dB. At $M=128$, $\sigma=10^{-3}$ the decoder is $0.8$\,dB below
the linear filter, which is $y_2/M^2$ there, and the decoder equals the
fitted $y_3/M^3$. For reference, the bit-level decoder
of \cite{wang20}, which replaces the decimator, reaches $82.7$ and
$99.7$\,dB at $\sigma=0$.

\begin{table}[t]
\centering
\caption{SNR (dB) versus the decimation ratio, $\sigma=0$, and the storage
between passes (bits)}
\label{tab:n}
\setlength{\tabcolsep}{3.5pt}
\begin{tabular}{@{}rcccccc@{}}
\toprule
& & \multicolumn{3}{c}{passes} & \multicolumn{2}{c}{storage}\\
\cmidrule(lr){3-5}\cmidrule(l){6-7}
$M$ & linear & 1 & 2 & 8 & $y[i]$ & bitstream\\
\midrule
32 & 62.8 & 63.9 & 65.0 & 66.0 & 17 & 64\\
64 & 76.7 & 78.7 & 80.9 & 82.0 & 20 & 128\\
128 & 90.4 & 93.8 & 96.4 & 97.5 & 23 & 256\\
256 & 103.4 & 108.6 & 112.0 & 113.4 & 26 & 512\\
512 & 116.1 & 123.7 & 127.7 & 129.1 & 29 & 1024\\
1024 & 128.5 & 138.9 & 143.9 & 145.9 & 32 & 2048\\
\bottomrule
\end{tabular}
\end{table}

\subsection{Dependence on the Decimation Ratio}
After eight passes the SNR improvement increases by $1.8$ to $4.4$\,dB per
doubling of $M$, from $3.2$\,dB at $M=32$ to $17.4$\,dB at $M=1024$
(Table~\ref{tab:n}). The decoder is the same for every $M$ and uses shifts
only. The time of one pass relative to the conversion time is the ratio of
the two clock periods for every $M$. The word stored between passes
increases by $N$ bits per doubling of $M$, whereas the bitstream doubles. In
a multi-rate converter the decimator is sized for the largest $M$; the
passes then run at each decimation ratio without a wider datapath, a second
filter or a constant per ratio. The values of Table~\ref{tab:n} are for
$\sigma=0$; with thermal noise the improvement is limited as in
Table~\ref{tab:main}, and the tolerance on $a_1$ is proportional to $1/M$
(Section~IV-C).\looseness=-1

\subsection{Effects of Replica Mismatch}
This subsection gives the SNR
for a mismatch between modulator and replica, without calibration and
after the gain and offset calibration that the linear filter also receives.
Mismatch values are given as multiples of $1/M$ where the dependence on $M$
was simulated, and at $M=64$ otherwise. A replica of a different structure
has a different quantization error: at $M=64$ and $K=8$ the SNR is
$73.0$\,dB with thresholds $\pm0.4$ instead of $\pm\frac12$ and $29.3$\,dB
($57.3$\,dB after gain calibration) with a feed-forward second-order loop, and
$49.2$\,dB with a first-order loop (linear filter $76.7$\,dB).

\input{fig_map}

The SNR is most sensitive to the first integrator gain (Fig.~\ref{fig:surf}).
At $M=64$ an error of $\pm1\%$ in $a_2$ ($M\Delta a_2=\pm0.64$) reduces the
improvement after eight passes from $5.3$ to $4.5$--$5.2$\,dB, and an error
of $\pm0.25\%$ in $a_1$ ($M\Delta a_1=\pm0.16$) reduces it to
$1.0$--$2.1$\,dB. The input enters the loop through $a_1$, so an error in
$a_1$ changes the quantization error in all $M$ cycles. Part of this loss is
a gain error of the estimate (Fig.~\ref{fig:tol}): without calibration the
improvement is halved at $M|\Delta a_1|=0.08$ to $0.20$ for $M=32$ to
$256$, after the gain calibration at $0.46$ to $0.78$, and the SNR stays
above that of the linear filter up to $M|\Delta a_1|=1$. The tolerance on
$a_1$ is therefore proportional to $1/M$.\looseness=-1

\input{fig_tol}

At $M=64$, a reset residue of $0.1\%$ of full scale in the first integrator
reduces the improvement from $5.3$ to $1.9$\,dB ($4.5$\,dB after
gain calibration); with $0.3\%$ the SNR is below that of the linear filter
without calibration and $3.5$\,dB above after it. The second integrator
tolerates residues about ten times larger. A known residue can be set as
the initial state of the replica.\looseness=-1

\begin{table}[t]
\centering
\caption{Replica mismatch and fitted replica ($N_c=129$, $M_c=64$), $M=64$,
$\sigma=0$, $K=8$, SNR (dB)}
\label{tab:mis}
\setlength{\tabcolsep}{2.5pt}
\begin{tabular}{@{}lccccc@{}}
\toprule
& & \multicolumn{2}{c}{replica nominal} & & \\
\cmidrule(lr){3-4}
modulator & linear & no cal. & gain cal. & fitted & value\\
\midrule
ideal & 76.7 & 82.0 & 82.1 & -- & --\\
gains $\times1.01$ & 76.5 & 68.6 & 78.2 & 80.8 & 1.0100\\
gains $\times1.03$ & 76.3 & 59.3 & 76.5 & 80.1 & 1.0299\\
leakage $0.99$ & 72.7 & 41.7 & 76.1 & 78.5 & 0.9900\\
offset $0.05$ & 76.5 & 75.3 & 78.8 & 81.2 & 0.0500\\
\bottomrule
\end{tabular}
\end{table}

\subsection{Fitting the Replica Parameters}
Without gain calibration the improvement is halved at $M|\Delta a_1|=0.08$
(Section~IV-C), so the replica parameters must be determined to a fraction
of $0.08/M$ at the largest decimation ratio in use. They are fitted to
decimator outputs measured at a decimation ratio $M_c$ for $N_c=2M_c+1$
known DC inputs $u_c$, spaced by $0.8/M_c$ over the input range $\pm0.8$. Let $\theta$ be
one parameter of the replica: a common factor of both integrator gains,
the leakage factor
$\lambda$ of the integrators ($x\leftarrow\lambda x+\dots$ in the recursion
of Section~II), or an offset $t$ added to $x_2$ at the quantizer input. With
$y^{(c)}$ the measured decimator output for $u_c$ and $Y_\theta(u_c)$ the
decimator output of the replica with the parameter value $\theta$,
\begin{equation}\label{eq:cost}
J(\theta)=\sum_{c=1}^{N_c}\bigl(y^{(c)}-Y_\theta(u_c)\bigr)^2
\end{equation}
is evaluated on a grid of $\theta$ (step $2\cdot10^{-5}$ for gains and
leakage, $2\cdot10^{-4}$ for the offset) with the other parameters at their
nominal values, and the value with the smallest $J$ is taken. The fitting uses
the same outputs and the same replica as the decoder; access to the
bitstream is not needed.

\begin{table}[t]
\centering
\caption{SNR (dB) with the replica fitted once, gains $\times1.01$, $K=8$}
\label{tab:cal}
\setlength{\tabcolsep}{3pt}
\begin{tabular}{@{}lcccc@{}}
\toprule
replica & $M=64$ & $128$ & $256$ & $512$\\
\midrule
\multicolumn{5}{@{}l}{$\sigma=0$}\\
nominal & 68.6 & 74.7 & 80.6 & 86.6\\
fitted & 80.8 & 96.6 & 112.9 & 128.7\\
exact & 80.7 & 96.6 & 112.8 & 129.3\\
linear filter & 76.5 & 90.2 & 103.6 & 116.5\\
\midrule
\multicolumn{5}{@{}l}{$\sigma=10^{-4}$}\\
nominal & 68.6 & 74.6 & 80.5 & 86.4\\
fitted & 80.4 & 91.8 & 96.5 & 99.6\\
exact & 80.6 & 91.9 & 96.5 & 99.6\\
linear filter & 76.4 & 88.6 & 95.9 & 99.6\\
\bottomrule
\end{tabular}
\end{table}

The replica parameters are properties of the modulator at its clock
frequency and do not depend on $M$, so the fitted values are valid for every
decimation ratio; the fitting is repeated if the clock frequency changes.
With $M_c=64$ ($N_c=129$) the fitted replica is within $0.6$\,dB of
the exact one at every $M$ of Table~\ref{tab:cal} for $\sigma=0$. For
$\sigma=10^{-4}$ the fitted gain error over ten noise realizations is at
most $5\cdot10^{-4}$ ($6.4\cdot10^{-4}$ for gains $\times1.03$), and the
SNR is at most $0.5$\,dB below that with the exact replica at every $M$ of
Table~\ref{tab:cal}. This error exceeds $0.08/M$ for $M\ge256$, where the
thermal noise limits the SNR. In
Table~\ref{tab:mis} the SNR with the fitted replica is above that of the
linear filter in every row; with $\sigma=10^{-4}$ in the fitting and in the
conversions these values change by at most $0.8$\,dB for the gains and the
leakage, and by up to $1.4$\,dB for the quantizer offset. The known inputs
must be accurate to the target resolution.\looseness=-1

When several parameters deviate
together ($a_1=1.008$, $a_2=0.985$, $\lambda=0.997$, $t=0.03$), successive
one-parameter grid searches from the nominal values do not find the true values.
A search of the four parameters together by differential evolution
\cite{storn97}, with about $10^4$ evaluations of $J$, gives $80.9$\,dB at
$M=64$ for $\sigma=0$ and $80.4$ to $80.9$\,dB for $\sigma=10^{-4}$ over ten
noise realizations; the exact replica gives $80.9$ and $80.7$\,dB, the
nominal replica $53.3$\,dB and the linear filter $75.1$\,dB. At $M=256$
with $\sigma=10^{-4}$ they give $90.4$ to $96.4$\,dB (exact replica
$96.4$\,dB, linear filter $94.2$\,dB).

\section{Conclusion}
The replica decoder keeps the cascade-of-integrators decimator of an
incremental converter: after the conversion the decimator filters the output
of a replica of the modulator, and each pass removes part of the
quantization error with shifts and additions. A prefilter sets the decimator
gain to $M^N$, so the update needs no constant that depends on $M$. Without thermal noise, eight passes
improve the SNR over the best linear filter by $5.3$ and $7.1$\,dB at $M=64$
and $128$. The decimator gain, the decoder and the replica parameters do not
depend on $M$; without thermal noise the improvement increases with $M$, the tolerance on $a_1$ is
proportional to $1/M$, and the word lengths increase with $\log_2M$. The
replica parameters are fitted once to decimator outputs at known inputs; for
a gain error of $1\%$ at $M=64$ the fitted replica gives $80.8$\,dB against
$68.6$\,dB with the nominal replica. A faster adaptive fitting of all parameters is left for future work.

\newpage
\bibliographystyle{IEEEtran}
\bibliography{refs}
\end{document}

%% file: fig_sys.tex
\begin{figure}[!t]
\centering
\resizebox{0.86\columnwidth}{!}{%
\begin{tikzpicture}[>=Stealth,font=\footnotesize,
  blk/.style={draw,minimum height=9mm,inner sep=2pt,align=center,fill=white},
  add/.style={blk,fill=gray!18}]
\node (u) at (0.15,0) {$u$};
\node[blk,minimum width=18mm] (mod) at (1.8,0) {$\Delta\Sigma$ modulator\\Fig.~\ref{fig:mod}};
\node[add,minimum width=18mm] (rep) at (1.8,-1.5) {replica\\$\mathcal R(\hat u_k)$};
\draw[->] (u)--(mod);
\draw[->] (mod.east)--node[above,font=\scriptsize]{$v[M{\cdot}i{+}j]$}(4.2,0);
\draw[->] (rep.east)--node[above,font=\scriptsize]{$\hat v_k[M{\cdot}i{+}j]$}(4.2,-1.5);
\draw[fill=white] (4.27,0) circle (2pt);
\draw[fill=white] (4.27,-1.5) circle (2pt);
\draw[fill=white] (5.0,-0.75) circle (2pt);
\draw[thick] (4.95,-0.70)--(4.32,-0.05);
\draw[densely dotted] (4.95,-0.80)--(4.32,-1.45);
\draw[<->] (4.53,-0.45) arc (135:225:0.42);
\node[blk,minimum width=11mm] (pre) at (6.1,-0.75) {$A(z)$};
\node[blk,minimum width=13mm] (coi) at (7.9,-0.75) {CoI$^N$};
\draw[->] (5.07,-0.75)--(pre);
\draw[->] (pre)--(coi);
\draw[dotted] (5.35,-1.4) rectangle (8.75,-0.1);
\node[font=\scriptsize,anchor=south] at (7.05,-0.1) {existing decimator, shared};
\node[add,minimum width=50mm] (upd) at (6.55,-2.65) {hold $y[i]$;\ \ $\hat u_0[i]=y[i]/M^N$\\[1pt]$\hat u_{k+1}[i]=\hat u_k[i]+\mu\,(y[i]-\hat y_k[i])/M^N$};
\draw[->] (coi.east)--(9.6,-0.75)--node[right,font=\scriptsize,align=left]{$y[i]$,\\$\hat y_k[i]$}(9.6,-2.65)--(upd.east);
\draw[->] (upd.west)--node[above,font=\scriptsize,pos=0.45]{$\hat u_k[i]$}(0.45,-2.65)--(0.45,-1.5)--(rep.west);
\fill (0.45,-2.65) circle (1.2pt);
\draw[->] (0.45,-2.65)--(-0.1,-2.65) node[left]{$\hat u_K[i]$};
\end{tikzpicture}}
\caption{Incremental converter with the proposed replica decoder; $i$
counts the conversions, $j=1,\dots,M$ the samples of a conversion and
$k=0,\dots,K-1$ the passes. The decimator, a prefilter $A(z)$ and a
$\mathrm{CoI}^N$, is shared: during the conversion the switch passes the
modulator output and $y[i]$ is held; afterwards it passes the output of the
replica, and each pass updates the estimate. Shaded blocks are added;
modulator, replica and decimator are reset at the start of the conversion
and of each pass.}
\label{fig:sys}
\end{figure}
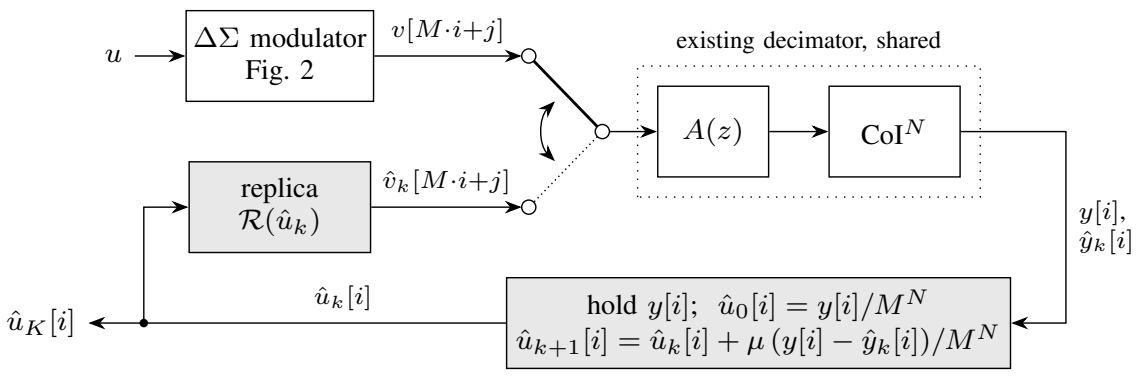

%% file: fig_mod.tex
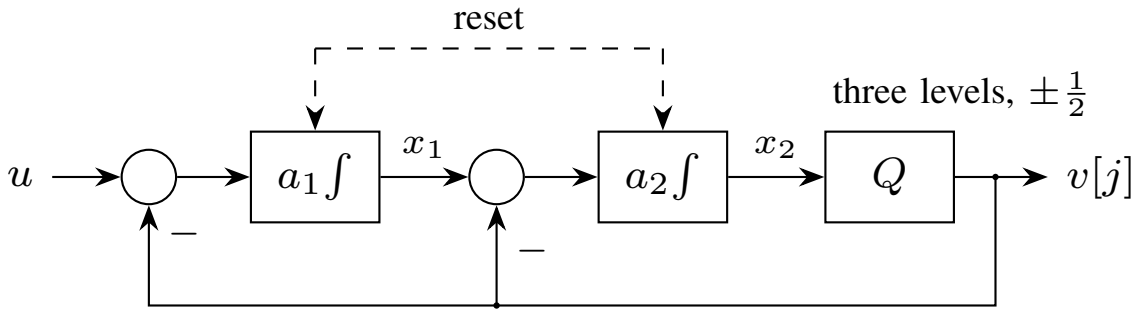
\begin{figure}[!t]
\centering
\begin{tikzpicture}[>=Stealth,font=\footnotesize,
  blk/.style={draw,minimum height=6mm,minimum width=8.5mm,inner sep=1.5pt},
  sum/.style={draw,circle,inner sep=0pt,minimum size=3.6mm},
  lab/.style={font=\scriptsize}]
\node (u) at (0,0) {$u$};
\node[sum] (s1) at (0.85,0) {};
\node[blk] (i1) at (1.95,0) {$a_1\!\int$};
\node[sum] (s2) at (3.15,0) {};
\node[blk] (i2) at (4.25,0) {$a_2\!\int$};
\node[blk] (q)  at (5.75,0) {$Q$};
\node (v) at (7.15,0) {$v[j]$};
\draw[->] (u)--(s1); \draw[->] (s1)--(i1);
\draw[->] (i1)--node[above,lab]{$x_1$}(s2); \draw[->] (s2)--(i2);
\draw[->] (i2)--node[above,lab]{$x_2$}(q); \draw[->] (q)--(v);
\coordinate (tap) at (6.45,0);
\fill (tap) circle (0.6pt);
\draw[->] (tap)--(6.45,-0.85)--(0.85,-0.85)--node[right,lab,pos=0.72]{$-$}(s1);
\fill (3.15,-0.85) circle (0.6pt);
\draw[->] (3.15,-0.85)--node[right,lab,pos=0.55]{$-$}(s2);
\node[lab,anchor=west] at (5.25,0.55) {three levels, $\pm\tfrac12$};
\draw[dashed,->] (1.95,0.85)--(i1); \draw[dashed,->] (4.25,0.85)--(i2);
\draw[dashed] (1.95,0.85)--(4.25,0.85);
\node[lab,anchor=south] at (3.1,0.85) {reset};
\end{tikzpicture}
\caption{Second-order modulator assumed in this letter:
$x_1\leftarrow x_1+a_1(u-v)$, $x_2\leftarrow x_2+a_2(x_1-v)$, $v=Q(x_2)$; both
integrators are reset at the start of a conversion.}
\label{fig:mod}
\end{figure}

%% file: fig_conv.tex
\begin{figure}[t]
\centering
\begin{tikzpicture}
\begin{axis}[
  width=\columnwidth, height=4.5cm,
  xmode=log, log basis x=2,
  xmin=0.9, xmax=36, ymin=-2, ymax=9,
  xtick={1,2,4,8,16,32}, xticklabels={1,2,4,8,16,32},
  ytick={-2,0,2,4,6,8},
  xlabel={passes $K$}, ylabel={SNR improvement (dB)},
  tick label style={font=\scriptsize}, label style={font=\scriptsize},
  legend style={font=\tiny, at={(0.98,0.24)}, anchor=south east, draw=none,
                fill=none, row sep=-2pt, legend cell align=left},
  ymajorgrids, grid style={gray!25},
]
\addplot[thick,black] coordinates {(1,1.947)(2,4.177)(3,4.682)(4,4.841)(6,5.212)(8,5.311)(12,5.477)(16,5.502)(24,5.520)(32,5.514)};
\addlegendentry{$\mu=1$, $M=64$}
\addplot[thick,gray] coordinates {(1,3.437)(2,6.067)(3,6.638)(4,6.765)(6,7.039)(8,7.140)(12,7.042)(16,7.301)(24,7.125)(32,7.309)};
\addlegendentry{$\mu=1$, $M=128$}
\addplot[thick,black,dashed] coordinates {(1,-0.583)(2,2.059)(3,3.400)(4,4.150)(6,4.754)(8,4.875)(12,5.043)(16,5.130)(24,5.202)(32,5.266)};
\addlegendentry{$\mu=1/2$, $M=64$}
\addplot[thick,gray,dashed] coordinates {(1,-1.070)(2,2.357)(3,4.341)(4,5.419)(6,6.400)(8,6.693)(12,6.886)(16,6.956)(24,6.976)(32,6.974)};
\addlegendentry{$\mu=1/2$, $M=128$}
\draw[densely dotted] (axis cs:0.9,0)--(axis cs:36,0);
\end{axis}
\end{tikzpicture}
\caption{SNR improvement of \eqref{eq:iter} over the linear filter versus the number of
passes, $\sigma=0$. Solid: $\mu=1$. Dashed: $\mu=1/2$. Dotted: linear filter.}
\label{fig:conv}
\end{figure}
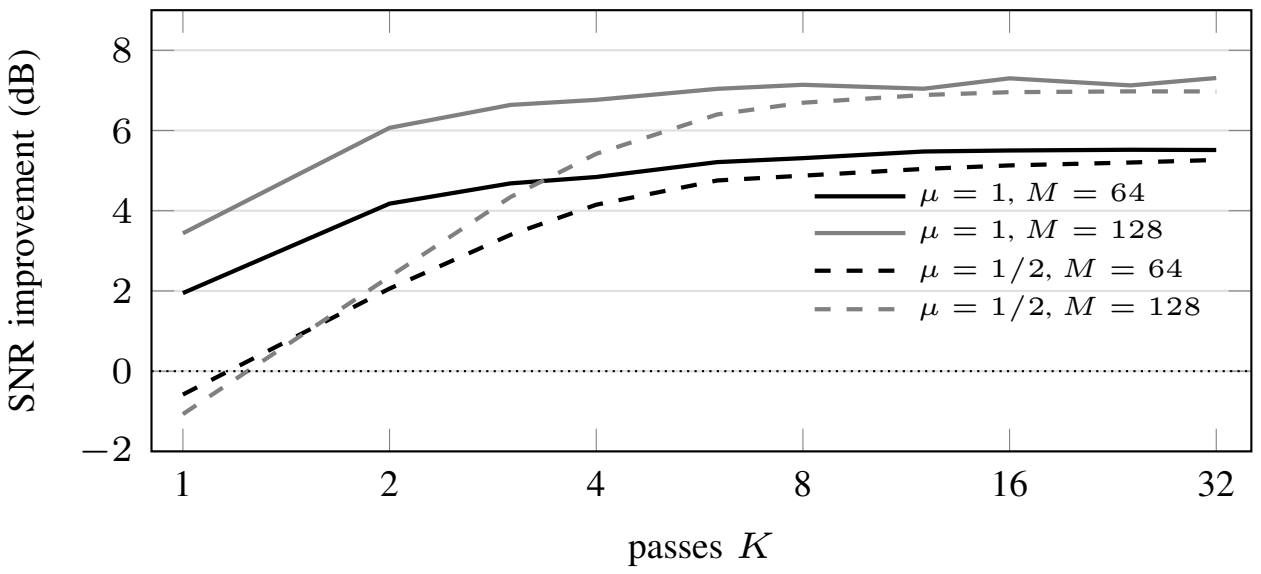

%% file: fig_tol.tex
\begin{figure}[t]
\centering
\begin{tikzpicture}
\begin{axis}[name=t1,width=0.53\columnwidth, height=4.1cm,
  xmin=-1, xmax=1, ymin=-16, ymax=11, xtick={-1,-0.5,0,0.5}, ytick={-15,-10,-5,0,5,10},
  title={no calibration}, title style={font=\footnotesize,yshift=-1.5mm,text height=1.6ex,text depth=0.4ex},
  xlabel={$M\,\Delta a_1$}, ylabel={SNR improvement (dB)},
  tick label style={font=\scriptsize}, label style={font=\scriptsize},
  legend style={font=\tiny, at={(0.5,0.04)}, anchor=south, draw=none, fill=none, row sep=-2pt, legend cell align=left},
  grid=major, grid style={gray!25}]
\addplot[thick,densely dotted,black] coordinates {(-1.000,-10.204)(-0.800,-8.228)(-0.600,-5.790)(-0.500,-4.378)(-0.400,-2.561)(-0.300,-0.526)(-0.250,0.454)(-0.200,1.649)(-0.150,2.673)(-0.100,3.175)(-0.050,3.523)(0.000,3.259)(0.050,3.044)(0.100,2.203)(0.150,1.113)(0.200,0.469)(0.250,-0.654)(0.300,-1.092)(0.400,-2.747)(0.500,-3.842)(0.600,-5.304)(0.800,-7.486)(1.000,-9.360)};
\addplot[thick,dashed,black] coordinates {(-1.000,-12.219)(-0.800,-10.269)(-0.600,-7.798)(-0.500,-6.297)(-0.400,-4.424)(-0.300,-2.249)(-0.250,-0.921)(-0.200,0.635)(-0.150,2.306)(-0.100,4.040)(-0.050,5.113)(0.000,5.311)(0.050,4.246)(0.100,2.658)(0.150,1.299)(0.200,-0.055)(0.250,-1.249)(0.300,-2.296)(0.400,-4.276)(0.500,-5.938)(0.600,-7.363)(0.800,-9.841)(1.000,-11.762)};
\addplot[thick,gray] coordinates {(-1.000,-13.787)(-0.800,-11.833)(-0.600,-9.370)(-0.500,-7.810)(-0.400,-5.970)(-0.300,-3.564)(-0.250,-2.163)(-0.200,-0.375)(-0.150,1.676)(-0.100,3.993)(-0.050,6.272)(0.000,7.140)(0.050,5.570)(0.100,3.080)(0.150,0.965)(0.200,-0.943)(0.250,-2.435)(0.300,-3.733)(0.400,-5.969)(0.500,-7.791)(0.600,-9.273)(0.800,-11.716)(1.000,-13.598)};
\addplot[thick,black] coordinates {(-1.000,-14.800)(-0.800,-12.866)(-0.600,-10.408)(-0.500,-8.839)(-0.400,-6.944)(-0.300,-4.577)(-0.250,-3.049)(-0.200,-1.234)(-0.150,1.013)(-0.100,3.943)(-0.050,7.632)(0.000,10.010)(0.050,7.018)(0.100,3.460)(0.150,0.737)(0.200,-1.366)(0.250,-3.060)(0.300,-4.477)(0.400,-6.894)(0.500,-8.751)(0.600,-10.286)(0.800,-12.759)(1.000,-14.684)};
\draw[densely dotted] (axis cs:-1,0)--(axis cs:1,0);
\end{axis}
\begin{axis}[name=t2,at={(t1.east)},anchor=west,xshift=1mm,width=0.53\columnwidth, height=4.1cm,
  xmin=-1, xmax=1, ymin=-16, ymax=11, xtick={-1,-0.5,0,0.5,1}, ytick={-15,-10,-5,0,5,10},
  title={gain calibrated}, title style={font=\footnotesize,yshift=-1.5mm,text height=1.6ex,text depth=0.4ex},
  xlabel={$M\,\Delta a_1$}, yticklabels={},
  tick label style={font=\scriptsize}, label style={font=\scriptsize},
  legend style={font=\tiny, at={(0.5,0.04)}, anchor=south, draw=none, fill=none, row sep=-2pt, legend cell align=left},
  grid=major, grid style={gray!25}]
\addplot[thick,densely dotted,black] coordinates {(-1.000,0.476)(-0.800,1.134)(-0.600,1.184)(-0.500,1.710)(-0.400,2.276)(-0.300,2.501)(-0.250,2.718)(-0.200,3.092)(-0.150,3.468)(-0.100,3.380)(-0.050,3.542)(0.000,3.417)(0.050,3.618)(0.100,3.547)(0.150,3.127)(0.200,2.977)(0.250,2.456)(0.300,2.912)(0.400,2.092)(0.500,2.092)(0.600,1.205)(0.800,0.604)(1.000,0.026)};
\addlegendentry{$M=32$}
\addplot[thick,dashed,black] coordinates {(-1.000,1.157)(-0.800,1.499)(-0.600,1.984)(-0.500,2.555)(-0.400,2.964)(-0.300,3.532)(-0.250,3.855)(-0.200,4.268)(-0.150,4.736)(-0.100,5.125)(-0.050,5.279)(0.000,5.420)(0.050,5.116)(0.100,4.776)(0.150,4.685)(0.200,4.111)(0.250,4.072)(0.300,3.791)(0.400,2.936)(0.500,2.440)(0.600,1.812)(0.800,1.339)(1.000,0.972)};
\addlegendentry{$M=64$}
\addplot[thick,gray] coordinates {(-1.000,2.538)(-0.800,3.019)(-0.600,3.578)(-0.500,3.877)(-0.400,4.077)(-0.300,4.847)(-0.250,5.301)(-0.200,5.580)(-0.150,6.092)(-0.100,6.480)(-0.050,6.917)(0.000,7.250)(0.050,7.134)(0.100,6.750)(0.150,6.156)(0.200,5.755)(0.250,5.271)(0.300,4.814)(0.400,4.390)(0.500,3.812)(0.600,3.436)(0.800,3.112)(1.000,2.427)};
\addlegendentry{$M=128$}
\addplot[thick,black] coordinates {(-1.000,4.526)(-0.800,4.939)(-0.600,5.540)(-0.500,5.785)(-0.400,6.085)(-0.300,6.732)(-0.250,7.079)(-0.200,7.340)(-0.150,8.013)(-0.100,8.579)(-0.050,9.465)(0.000,10.037)(0.050,9.252)(0.100,8.376)(0.150,7.807)(0.200,7.382)(0.250,7.172)(0.300,6.805)(0.400,6.054)(0.500,5.673)(0.600,5.074)(0.800,4.878)(1.000,4.209)};
\addlegendentry{$M=256$}
\draw[densely dotted] (axis cs:-1,0)--(axis cs:1,0);
\end{axis}
\end{tikzpicture}
\caption{SNR improvement over the linear filter after $K=8$ passes versus the
error $\Delta a_1$ of the first integrator gain of the replica, multiplied
by $M$; $\sigma=0$, $a_2$ exact. Right: after a gain and offset calibration
of the estimate.}
\label{fig:tol}
\end{figure}
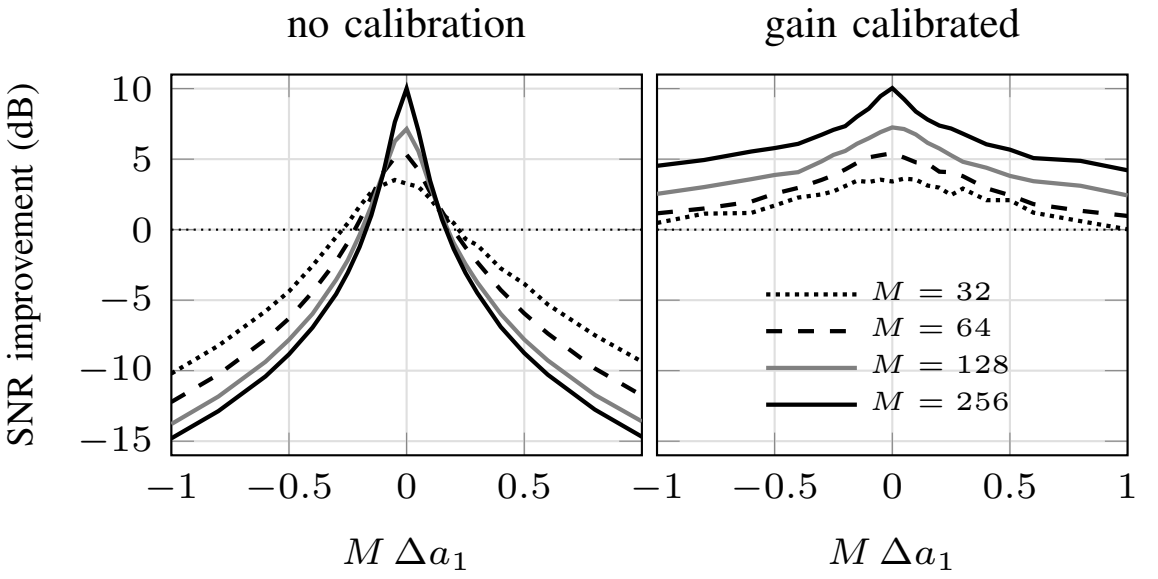